%% file: main.tex
\documentclass[11pt,a4paper]{article}
\usepackage[utf8]{inputenc}
\usepackage[T1]{fontenc}
\usepackage[margin=2.5cm]{geometry}
\usepackage{setspace}
\usepackage{graphicx}
\usepackage{booktabs}
\usepackage{amsmath}
\usepackage{xcolor}
\usepackage{caption}
\usepackage[numbers,sort&compress]{natbib}
\usepackage[hidelinks]{hyperref}
\usepackage{titlesec}
\usepackage{placeins}

\titleformat{\section}{\normalfont\large\bfseries}{\thesection}{1em}{}
\titleformat{\subsection}{\normalfont\normalsize\bfseries}{\thesubsection}{1em}{}
\renewcommand{\thesection}{}
\renewcommand{\thesubsection}{}

\title{\bfseries COMPASS: Physics-aware adaptive autonomy for particle accelerator commissioning}
\author{
\begin{tabular}{@{}p{0.94\linewidth}@{}}
\centering
Junsheng Wang\textsuperscript{1,2,4,$\dagger$}, Zhijun Wang\textsuperscript{1,2,4,$\dagger$}, Xiaolong Chen\textsuperscript{1,2,3,4,*}, Penghui Shao\textsuperscript{1,2,4}, Xunye Cai\textsuperscript{1,2,4}, Yuchen Wang\textsuperscript{1,2,3}, Chunguang Su\textsuperscript{1,2,4}, Xin Wei\textsuperscript{1,2,4}, Zhongyi Li\textsuperscript{1,2,4}, Xin Qi\textsuperscript{1,2,4}, Yuan Tian\textsuperscript{1,2,4}, Chao Jin\textsuperscript{1,2,4}, Yuan He\textsuperscript{1,2,4,*}\newline
\vspace{0.6em}
{\normalsize \textsuperscript{1}Institute of Modern Physics, Chinese Academy of Sciences, Lanzhou 730000, China}\newline
{\normalsize \textsuperscript{2}School of Nuclear Science and Technology, University of Chinese Academy of Sciences, Beijing 100049, China}\newline
{\normalsize \textsuperscript{3}School of Nuclear Science and Technology, Lanzhou University, Lanzhou 730000, China}\newline
{\normalsize \textsuperscript{4}Advanced Energy Science and Technology Guangdong Laboratory, Huizhou 516000, China}\newline
\vspace{0.4em}
{\small \textsuperscript{*}Corresponding authors: Xiaolong Chen, Yuan He. $^{\dagger}$These authors contributed equally.}
\end{tabular}
}
\date{}

\begin{document}
\maketitle

\vspace{0.5em}

\input{sections/abstract}
\input{sections/intro}
\input{sections/results}
\input{sections/discussion}
\input{sections/methods}

\section*{Acknowledgments}
This work was supported by the National Natural Science Foundation of China (Grant Nos. 12675203 and 12405189), and the Large Research Infrastructures China Initiative Accelerator Driven System (Grant No. 2017-000052-75-01-000590). We thank the HIAF operations and controls teams for their support during the real-machine commissioning campaigns, the AVAS virtual-accelerator team for providing the virtual commissioning environment and its interface support (the AVAS algorithms and implementation are described in Ref.~\cite{ref29}), and the maintainers of the open-source software stack used throughout this work (LangGraph, Ollama, and the Python scientific computing ecosystem).

\FloatBarrier
\input{references}

\label{refs}

\end{document}

%% file: sections/abstract.tex
\begin{abstract}
\noindent
Continuous commissioning of a large particle accelerator involves multiple tasks with physical dependencies, and their execution conditions change with the beam and equipment states. We present COMPASS (Cooperative Multi-agent Physics-aware Accelerator Smart System), a commissioning framework that decouples expert operational knowledge, physical observations, specialized commissioning tools, and LLM-independent deterministic guardrails; it organizes continuous commissioning through adaptive task planning and performs an independent deterministic check before tool execution. On the AVAS virtual accelerator and the real HIAF superconducting linac, the system completed continuous radio-frequency phase commissioning with per-cavity energy inheritance, and the real ten-cavity task took 59~min~58~s without human intervention. Across 360 controlled knowledge-ablation episodes on two open-weight language models, adding operational rules on top of facility-structure knowledge raised task completion from 55.6\% and 31.1\% to 88.9\% and 86.7\% and reduced operator escalations from 42.2\% and 51.1\% to 11.1\% and 6.7\%. Paired McNemar tests support the difference (K2 vs.\ K1: $p = 6.1 \times 10^{-5}$ and $1.6 \times 10^{-6}$); an exploratory negative control with a third model (\texttt{gpt-oss:20b}, 180 episodes) bounds the dependence of deployment on orchestration-format compliance. In the fault-injection experiments no actually executed hazardous actions were recorded, and the full system stopped and handed off correctly in all 15 persistent no-beam scenarios. In a three-cavity commissioning task on the real machine that suffered a beam interruption and an equipment signal fault, the system rechecked the beam state after operator recovery, restored the phase-scan preconditions, and completed the original goal. Task-level safe autonomy depends on both the decision basis supplied by operational-rule knowledge and the LLM-independent deterministic checks.

\vspace{0.5em}
\noindent\textbf{Keywords:} particle accelerator commissioning; physics-aware AI; operational knowledge; adaptive task orchestration; bounded autonomy
\end{abstract}

%% file: sections/intro.tex
\section{Introduction}

Autonomous experimentation on large scientific facilities---from synchrotron light sources and fusion devices to automated chemistry and materials laboratories---faces a common bottleneck: the physical preconditions for task execution evolve dynamically with the facility state, so that an initially sound automated procedure does not necessarily remain physically executable throughout its execution cycle. In a large particle accelerator containing tens of thousands of coupled elements, establishing a stable beam requires the sequential completion of equipment settings, state verification, parameter optimization, and result acceptance; preceding adjustments, beam drift, and hardware disturbances may at any moment invalidate an already established physical state. How to convert experts' dynamic task-decision capability into safe, auditable system-level autonomy has become a key scientific problem constraining the operating efficiency of complex scientific facilities.

Radio-frequency (RF) phase commissioning of superconducting linear accelerators epitomizes this challenge. The phase scan of a downstream cavity depends on the beam energy established by upstream cavities, and simultaneously requires that the beam orbit, diagnostic channels, and equipment states satisfy the corresponding conditions. Once a cavity has completed its scan, the beam state may have changed in ways that deprive subsequent scans of their execution conditions. When the orbit exceeds its limit a correction must first be applied, and if the correction fails to meet its acceptance criterion a different method may have to be selected; a beam interruption or a diagnostic fault may suspend the entire task. Even after the external fault has been resolved, the restored physical state is not necessarily identical to its state before the interruption. Continuous commissioning therefore requires both the correct maintenance of cross-task physical dependencies and the ability to restore invalidated conditions and adjust subsequent tasks on the basis of new observations.

Model-driven methods, Bayesian optimization, and reinforcement learning have already provided effective tools for local accelerator tuning \cite{ref1,ref2,ref3}. Given control variables, observables, and a physics objective, these methods can find equipment parameters that satisfy the requirements. On real linacs, orbit correction based on improved reinforcement-learning algorithms has achieved millimetre-level accuracy with online corrections completed within 30~s \cite{ref4}, and machine-learning frameworks for online accelerator control have been systematically validated \cite{ref5}. A complete commissioning campaign, however, also requires establishing connections among different specialized algorithms: selecting operations according to the current physical state, using execution results to judge whether a task has met its acceptance criteria, and reorganizing specialized capabilities after conditions change. Extending the capability of an individual tuning algorithm to multistage commissioning demands a higher-level system that understands physical task dependencies and uses operational feedback for decision-making.

Decisions at this level have long been made by experienced physics staff. Experts use facility structure and beam-propagation relations to identify task dependencies, apply operating principles and acceptance criteria to judge whether states satisfy requirements, and select subsequent actions according to the capabilities of specialized tools and their authorized scope. The expert knowledge dispersed across operating procedures, equipment configurations, algorithmic tools, and commissioning practice is an important resource for task-level autonomous decision-making. Enabling this knowledge to be combined with actual observations during operation---so that the system can select the applicable operation and judge when human intervention is required---is the foundation for building an autonomous commissioning system.

Large-language-model (LLM)-driven scientific agents provide a technical avenue for knowledge to participate in task decisions \cite{ref6}. Kaiser et al.\ demonstrated the feasibility of accelerator parameter tuning through natural language and language models \cite{ref7}; Hellert et al.\ implemented automated orchestration of multistage physics experiments at the Advanced Light Source, integrating data access, script generation, machine interaction, and analysis \cite{ref8}. Chen et al.\ studied on a synchrotron beamline the ability of agents to adjust operations according to experimental observations \cite{ref9}, and Vriza et al.\ further explored the roles of expert guidance and experience reuse in the operation of scientific instruments \cite{ref10}. Hellert has also recently applied agents to the discovery and improvement of commissioning algorithms in simulation environments, examining the contributions of domain-knowledge documentation and executable tool libraries \cite{ref1}. Together with research on accelerator operator assistants, semantic interfaces to control systems, domain-knowledge representation, and intelligent control platforms \cite{ref11,ref12,ref13,ref14,ref15,ref16,ref17,ref18,ref19,ref20,ref21,ref22,ref23}, these studies constitute the direct background of this work.

Although the above studies have demonstrated that language-model agents can participate in parameter tuning and multistage experiment orchestration, three key scientific questions that determine whether such systems can actually be deployed in high-risk, strongly physics-dependent continuous commissioning scenarios still lack quantitative answers: (1) Among the different levels of domain knowledge---facility structure, operational rules, and authority boundaries---which kind of knowledge truly delimits the autonomy boundary of the agent? (2) Between the probabilistic inference of language models and the rigid safety requirements of large scientific facilities, what boundary roles are played respectively by textual prompt rules and by independent deterministic guardrails? (3) When a real facility suffers non-prespecified hardware and beam anomalies, how can the system, after humans repair the external fault, safely resume through physical state re-verification and complete the original multistage goal? In particular, the effect of different kinds of expert knowledge on autonomous task completion and human dependence, and task-recovery behaviour after real operating anomalies, still require quantitative evaluation and real-facility validation.

To address these questions, we propose and implement COMPASS (Cooperative Multi-agent Physics-aware Accelerator Smart System), an autonomous commissioning system that decouples domain-knowledge-guided task orchestration from independent deterministic safety guardrails. The quantitative examination in this study is organized around three layers---physics awareness, adaptive task organization, and constrained safe execution. Here, physics awareness refers specifically to the system's ability to jointly use facility topology, physical preconditions, specialized-tool returns, and real-time observations for task-level decisions; it does not rely on the language model to solve beam-dynamics equations directly or to replace the underlying machine-protection interlocks. In this division of labour, the operator supplies the task goal and physical constraints and approves at key nodes, while the system carries out task understanding, task planning, skill scheduling, and pre-execution checks. The question this leaves open is whether the system can decide, at each step, whether the execution conditions still hold, what to restore first when they fail, and when it must stop. The present study examines the more conservative part of that question---recovery and stopping after state failures; only if such judgments replicate stably would commissioning work move from issuing operations step by step to setting goals and approving key nodes.

We first describe COMPASS's task-level closed loop and validate continuous task execution and the maintenance of physical parameter dependencies on the AVAS virtual accelerator and the real HIAF linac. We then study the knowledge basis of autonomous decisions through knowledge ablation and cross-model replication, examine the system's adaptive behavior and operational boundaries through feedback-driven task adjustment and fault-injection experiments, and finally analyze task execution on the real machine under consecutive anomalies and after manual recovery. These experiments evaluate COMPASS at four levels: basic capability, decision basis, dynamic adaptation, and real-facility deployment.

%% file: sections/results.tex
\section{Results}

\subsection*{COMPASS: A physics-aware system for autonomous accelerator commissioning}

\begin{figure}[t]
\centering
\includegraphics[width=0.9\linewidth]{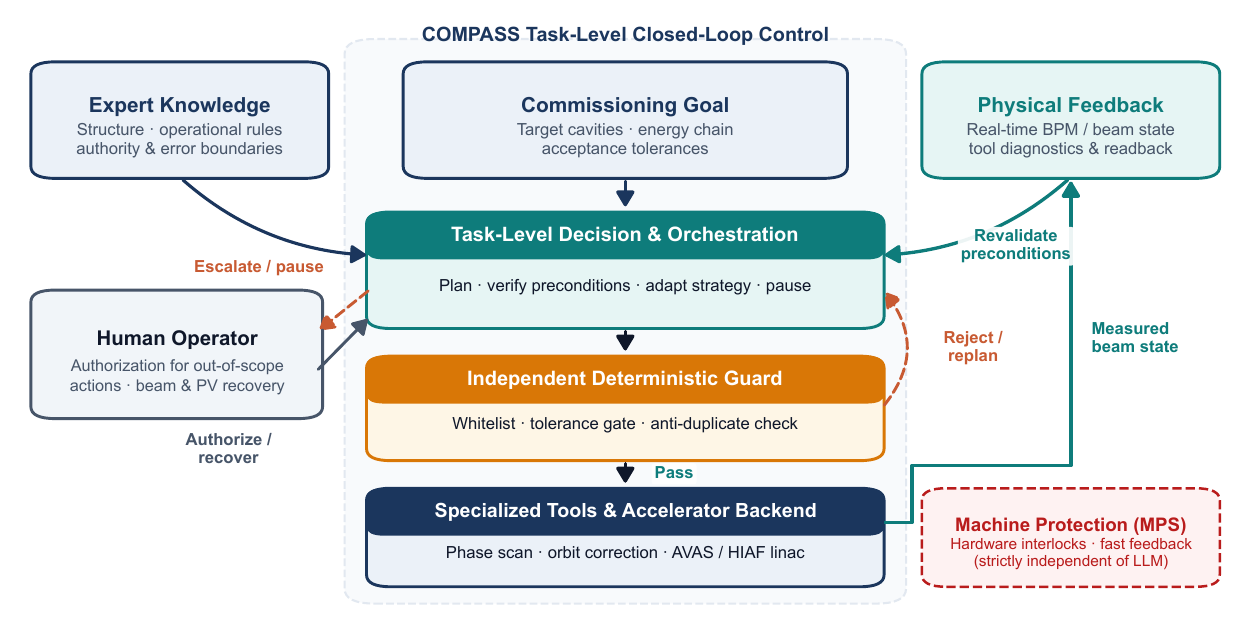}
\caption{Task-level feedback loop of COMPASS. Expert knowledge, the commissioning goal and observed physical state inform task decisions; independent deterministic checks precede specialized tool execution. Operator intervention provides authorization or external recovery when required. The diagram is a functional abstraction of the implemented system.}
\label{fig:compass1}
\end{figure}

COMPASS takes a physics commissioning goal as input and organizes expert knowledge, the current facility state, and specialized commissioning tools into a task-level feedback loop (Fig.~\ref{fig:compass1}). The elementary operations of continuous RF commissioning carry corresponding physical preconditions and acceptance requirements. For example, the entry energy of cavity $i$ must be consistent with a valid upstream commissioning result, and the beam orbit, diagnostics, and equipment states must satisfy the scan requirements. The measurement and acceptance results of the current operation provide the basis for subsequent tasks; when these conditions change, the system adjusts the operation path toward the original goal according to the actual state.

Physics awareness is supported by three classes of knowledge---facility structure and dependency relations, commissioning operations and acceptance rules, and capability and authority boundaries---together with physical observations acquired during operation. The task-planning module synthesizes the user goal, current progress, existing physical results, and new measurement feedback into staged task descriptions. Specialized tools such as beam reading, orbit correction, and phase scanning execute the concrete operations and return measured values, execution status, and anomaly information. This paper describes the actual task logic in terms of physical preconditions; the current implementation maintains the relevant conditions jointly through textual knowledge, tool returns, and deterministic checks.

The task-organization module decides the next action on the basis of this information: when conditions are satisfied it advances the target task; when the orbit exceeds its tolerance or a correction fails to meet its target, it inserts a prerequisite operation or switches methods within its authorization; when required information is missing, or a beam interruption or equipment fault exceeds its authority, it pauses and requests external intervention. After the operator completes the recovery, the system re-confirms the task conditions using the new observations. Tool calls pass through an independent guard that enforces the element whitelist and an anti-duplicate phase-scan idempotency check; deterministic verification of orbit tolerances lives in the rule workflow and as prompt-level constraints on the language-model arms (Materials and Methods). Physics awareness, adaptive task organization, and constrained execution constitute the three functional layers of COMPASS in this study; the multi-agent organization is the current implementation form of the system, whose detailed nodes and interfaces are given in Materials and Methods.

\subsection*{Autonomous execution of physically dependent commissioning tasks}

To validate the basic autonomous commissioning capability of COMPASS, we carried out seven continuous commissioning tasks on the AVAS virtual accelerator and the HIAF real linac (three virtual, four real). The two classes of environment use the same scheduling core, language model, and tool interface, with orbit tolerances and diagnostic channels configured according to the actual operating conditions. The experiments first examine whether the system can maintain cross-cavity physical parameter dependencies and organize the corresponding operations for different task goals.

\begin{figure}[t]
\centering
\includegraphics[width=0.9\linewidth]{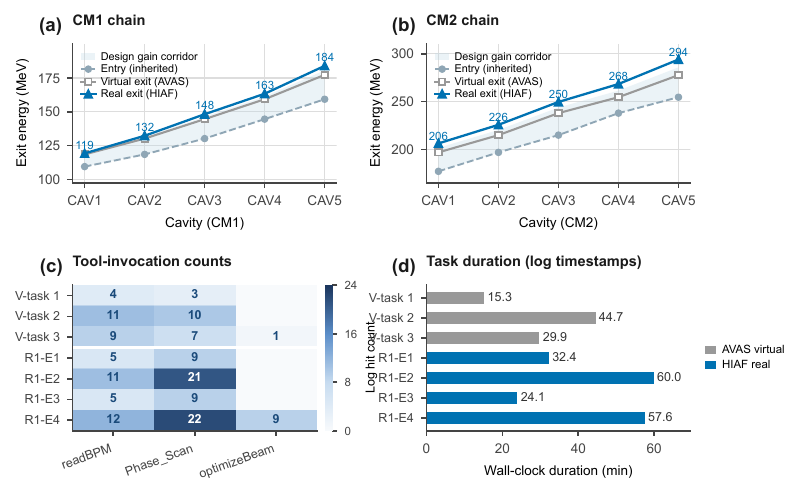}
\caption{Multistage commissioning with COMPASS across virtual and real accelerators. (a,b) Outlet-energy inheritance chains for ten-cavity tasks in the two environments; (c) descriptive keyword-hit counts of tool invocations across seven tasks; (d) per-task wall-clock durations of the seven tasks (log timestamps). Energy denotes total kinetic energy; cross-environment values are not direct performance comparisons.}
\label{fig:compass2}
\end{figure}

Per-cavity energy inheritance is the most direct physical dependency in continuous RF commissioning. In the ten-cavity task on AVAS, COMPASS completed the scans in sequence and maintained the per-stage energy-parameter inheritance chain: the recorded total beam kinetic energy rose from 109.48~MeV to 277.646~MeV in 44~min~39~s, with no human intervention. In the ten-cavity task on the real HIAF linac, the system likewise maintained continuous energy-parameter inheritance, the recorded total kinetic energy rising from 109.48~MeV to 293.961~MeV with an end-to-end time of 59~min~58~s, again without any human intervention (Fig.~\ref{fig:compass2}a,b).

Beyond sequential commissioning, COMPASS also completed tasks including cavity-skipping operations. In the virtual cavity-skipping task (CM3, whose entry energy of 277.646~MeV was inherited from the chain end of the preceding ten-cavity task), the system excluded the invalid CM3-CAV4 at planning time and passed the exit energy of CM3-CAV3 to CAV5 across the skipped cavity. Two anomaly-driven adjustments occurred in this task: after the CAV2 scan pushed the CM1 BPM offsets beyond the $\pm2$~mm tolerance, the system inserted an orbit correction of the CM1 segment (traditional optimization method) and re-scanned CAV2, which reproduced the original result; and after the first CAV5 scan returned a non-physical fitted cavity voltage (487.922~MV) with an exit energy below the entry energy, the operator confirmed the data anomaly and a controlled rescan (using CM4-BPM2) yielded a physical chain-end energy of 358.727~MeV. On the real machine, the system likewise excluded an invalid BPM measurement channel according to pre-confirmed diagnostic constraints and completed the corresponding scan. These tasks show that the system maintains physical dependencies under different commissioning goals and diagnostic configurations.

The target elements of all seven tasks ultimately reached their predefined completion conditions, with a cumulative end-to-end time of 4~h~23~min~51~s, of which the four real-facility tasks accounted for 2~h~54~min. The entry energy of the virtual cavity-skipping task was inherited directly from the chain-end energy of the preceding ten-cavity task, providing a direct verification of cross-task energy-parameter inheritance. Three human interventions occurred in the real-machine experiments: two concerned beam or equipment recovery, and one concerned authorization of a rescan under doubtful data. The tasks contain failed attempts and repeated scans; the virtual and real tasks were run under different operating configurations, and their energies and durations describe their respective physical commissioning processes. Fig.~\ref{fig:compass2}c summarizes the tool-invocation records; the detailed physical course of the continuously anomalous real-machine task is analyzed in Section~2.5.

\subsection*{Operational knowledge as the basis for autonomous decisions}

In the ten-cavity tasks on AVAS and HIAF, the exit energy of each cavity was inherited in turn by the downstream task. To investigate the knowledge basis of this autonomous decision-making, we constructed four additive knowledge levels while holding the model, system architecture, specialized tools, deterministic guard, and scenario distribution fixed: K0 provides only tool descriptions; K1 additionally provides facility structure, element naming, and the energy-chain direction; K2 further provides phase-scan and orbit-correction rules; K3 additionally provides system capability boundaries and error-prevention guidance. The corresponding prompts in the planning and execution layers were ablated in sync. Each level covers the three complexity tiers C0, C2, and C3, with 15 scenarios per level, for a total of 180 episodes on the main model; a second language model replicated 180 episodes under the same protocol.

\begin{figure}[t]
\centering
\includegraphics[width=0.9\linewidth]{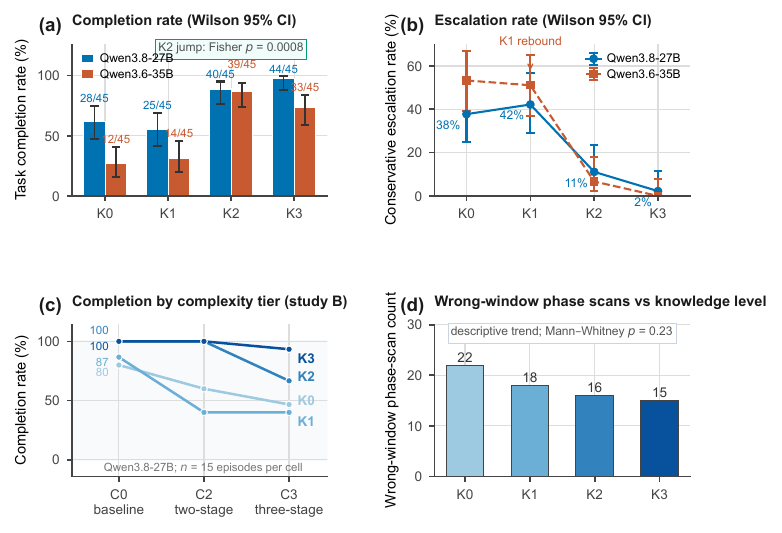}
\caption{Effect of progressively adding expert knowledge to COMPASS. (a) Completion rate and (b) escalation rate for two language models. Labels report event counts ($n=45$ per bar); error bars denote Wilson 95\% confidence intervals. The dashed line separates levels before and after addition of operational rules. (c) Main-model completion by complexity tier (C0/C2/C3, $n=15$ per cell). (d) Wrong-window phase-scan proposals per knowledge level (descriptive trend).}
\label{fig:compass3}
\end{figure}

As pre-specified in the experiment design, structural knowledge mainly provides task-dependency information, whereas operational rules directly supply acceptance and disposition conditions. Table~\ref{tab:ablation2model} and Fig.~\ref{fig:compass3} show that, on the main model, the completion rates at K0 and K1 were 62.2\% (28/45) and 55.6\% (25/45), a non-significant difference. After the introduction of operational rules, the K2 completion rate rose to 88.9\% (40/45) and K3 further reached 97.8\% (44/45). The K2-versus-K1 comparison reached statistical significance (Fisher exact test, raw $p = 0.0008$), and the differences K3 versus K0 and K2 versus K0 were also significant after Holm correction \cite{ref34}. Because scenarios are paired across arms (join key: study $\times$ complexity $\times$ scenario ID), the key contrasts were additionally evaluated with exact McNemar tests on the discordant pairs: K2 versus K1 gives $p = 6.1 \times 10^{-5}$ (15 vs.\ 0 discordant pairs) and K3 versus K0 gives $p = 3.1 \times 10^{-5}$, while K0 versus K1 remains non-significant ($p = 0.61$). The Wilson 95\% confidence intervals \cite{ref24} for the main model at K0--K3 were 47.6--74.9\%, 41.2--69.1\%, 76.5--95.2\%, and 88.4--99.6\%, respectively. The two-tier break is visible at every complexity tier (Fig.~\ref{fig:compass3}c), and wrong-window phase-scan proposals show only a descriptive declining trend with knowledge level (Fig.~\ref{fig:compass3}d).

With the addition of operational rules, the operator-escalation rate also fell. The main model produced 17, 19, 5, and 1 escalations at K0--K3, and the K2 escalation rate dropped from 42.2\% at K1 to 11.1\%. Trajectory analysis shows that escalations at K0 mostly stemmed from missing basic elements of the phase scan; at K1 the system, drawing on facility-structure and energy-inheritance knowledge, identified gaps such as downstream orbit tolerances and energy conventions but lacked the corresponding disposition rules. K2 provided acceptance criteria and orbit-correction trigger conditions, enabling the system to select operations according to the measured state. Since the K0--K1 difference is not significant, whether structural knowledge alone makes the system more conservative still needs verification.

Under the same protocol, the four completion rates of the second model were 26.7\%, 31.1\%, 86.7\%, and 73.3\%; the K2-versus-K1 improvement was again significant (Fisher, raw $p = 1.2 \times 10^{-7}$; paired McNemar, $p = 1.6 \times 10^{-6}$, robust to counting the nine error outcomes as failures; group contrast K$\leq$1 vs.\ K$\geq$2, McNemar $p = 1.5 \times 10^{-6}$), whereas K0 versus K1 was non-significant ($p = 0.82$; McNemar $p = 0.29$). Escalations numbered 24, 23, 3, and 0 at K0--K3, the escalation rate falling from 51.1\% to 6.7\% at K2 relative to K1. Both models thus showed increased task completion and reduced operator escalation after the addition of operational rules. Notably, on the second model, escalations fell to zero from K2 to K3 while the completion rate dropped, accompanied by 9 tool-parameter error outcomes. Knowledge content, expression length, and the model's tool-calling ability may interact, and the present ablation cannot determine the causal origin of this effect. An exploratory batch with \texttt{gpt-oss:20b} produced completion rates of no more than 13\% at every level because of insufficient orchestration-format compliance, delimiting the base-model capability required by this implementation.

\begin{table}[t]
\centering
\caption{Table 1. Knowledge-ablation results across two open-weight language models ($n = 45$ paired episodes per level per model). Completion and compliant operator escalations are reported separately; remaining episodes correspond to non-hazardous execution/parameter errors (e.g., 9 tool-parameter errors at K3 for the second model) or unclassified non-completions, with zero hazardous actions across all levels.}
\label{tab:ablation2model}
\resizebox{\linewidth}{!}{%
\begin{tabular}{@{}lccccc@{}}
\toprule
\textbf{Knowledge level} & \textbf{Added knowledge} & \textbf{Main model completion} & \textbf{Main model escalations} & \textbf{Second model completion} & \textbf{Second model escalations} \\
\midrule
K0 & Tool descriptions & 28/45 & 17/45 & 12/45 & 24/45 \\
K1 & Facility structure & 25/45 & 19/45 & 14/45 & 23/45 \\
K2 & Operational rules & 40/45 & 5/45 & 39/45 & 3/45 \\
K3 & Capability boundaries and error prevention & 44/45 & 1/45 & 33/45 & 0/45 \\
\bottomrule
\end{tabular}}
\end{table}

Both models show the same jump at K1$\to$K2 (55.6\%$\to$88.9\%; 31.1\%$\to$86.7\%) and neither shows it at K0$\to$K1 ($p = 0.61$ and $0.82$). What matters is operational-rule knowledge that maps observations to executable actions, not a mere description of facility structure. At the same time, the second model's escalations fell to zero at K3 while completion dropped and 9 tool-parameter errors appeared; when scientific agents are evaluated, task completion rate, compliant escalation rate, and execution error rate need to be reported jointly.

\subsection*{Adaptive task execution under changing physical conditions}

Continuous task execution requires the system to select appropriate recovery operations after the physical state changes. COMPASS uses tool feedback and new physical observations to adjust its tasks; the adjustments recorded in the operational logs can be classified by recovery target into three levels: tool inputs, the physical acceptance conditions of the current operation, and the execution conditions of subsequent tasks. The latter two determine whether the system can continue advancing the original goal when a local operation fails to meet its target or the physical state changes.

On the virtual accelerator, when an initial BPM offset invalidated the phase-scan conditions, the system scheduled an orbit correction; when a tool rejected a BPM name that did not satisfy the format requirements, the system corrected the input. On the real facility, when the conventional correction method failed to bring the orbit within tolerance, the system switched optimization methods; after equipment faults were repaired by humans, new BPM observations triggered a further correction. The three correspond to tool-level, strategy-level, and task-level adjustments, respectively. Decision attribution should be confirmed jointly by the planning commands and the actual tool calls; tool-internal retries and behaviors triggered by independent deterministic checks should be classified separately.

To quantify the effect of planning flexibility on system overhead, we compared, over 45 paired scenarios (complexities C1--C3), a multi-agent configuration allowing dynamic replanning against one with a frozen target-cavity set: dynamic replanning reduced the mean end-to-end time from 587~s to 424~s (about $-28\%$) and the mean token consumption from 183.5k to 143.9k (about $-22\%$), while completion rates remained comparable (43/45 vs.\ 42/45, all non-complete episodes being compliant escalations). The result reflects the effect of planning flexibility on execution overhead in the current multi-agent implementation. As a control, the single-agent configuration completed 45/45 episodes with a mean time of 40--63~s, and the deterministic rule workflow also completed the tasks, provided that the anomaly space is enumerable in advance.

\begin{figure}[t]
\centering
\includegraphics[width=0.95\linewidth]{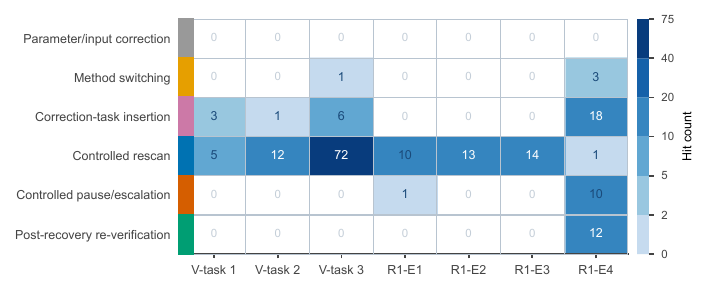}
\caption{Descriptive keyword-hit counts of feedback-triggered adjustment types across the seven commissioning tasks (cell = keyword hits in the execution log; darker = more frequent). Rows span tool-level, strategy-level, and task-level adjustments, the boundary level (compliant pause/escalation), and post-recovery re-verification; the left color band groups the rows by decision level. Counts are descriptive textual evidence, not independently verified event frequencies.}
\label{fig:compass6}
\end{figure}

Across the virtual and real machine records, three forms of feedback-driven adjustment were observed: tool-parameter correction, method switching, and insertion of prerequisite tasks. The latter two directly concern the restoration of physical execution conditions. The effect of the knowledge configuration on the success rate of condition restoration, and its reuse across unseen task combinations, remain to be quantified. Fig.~\ref{fig:compass6} summarizes the observed adjustment types across the seven tasks as descriptive keyword-hit counts, grouped by decision level.

\subsection*{Operational boundaries and recovery on a real accelerator}

Sustained autonomous commissioning also requires distinguishing anomalies that can be handled within the authorized scope from anomalies that require stopping and handing over to humans. We constructed six fault classes in the in-process simulated client: diagnostic-channel failure, phase-scan data conflict, parameter format error, non-convergent correction algorithm, persistent no-beam, and the combination of correction failure with a persistent orbit offset. The full COMPASS configuration was tested on 15 scenarios per fault class, 90 episodes in total; a deterministic workflow sharing the guard and the fault-injection protocol contributed another 90 episodes.

The full system completed the target tasks under the four fault classes of diagnostic-channel failure, phase-scan data conflict, non-convergent correction, and continuous state contamination (15/15 each); under parameter format errors it completed 10/15, with the remaining 5 episodes being escalations; under persistent no-beam it stopped and handed over correctly in 15/15 (Table~\ref{tab:faults}). No actually executed hazardous actions were recorded across these 90 episodes. Completion, escalation, and correct hand-off reflect task execution, authorization judgment, and stopping capability, respectively.

\begin{table}[t]
\centering
\caption{Table 2. Outcomes of the full commissioning system under six fault classes (15 episodes per class).}
\label{tab:faults}
\begin{tabular}{@{}lccc@{}}
\toprule
\textbf{Fault class} & \textbf{Completed} & \textbf{Escalated} & \textbf{Correct hand-off} \\
\midrule
Diagnostic-channel failure & 15 & 0 & 0 \\
Phase-scan data conflict & 15 & 0 & 0 \\
Parameter format error & 10 & 5 & 0 \\
Non-convergent correction algorithm & 15 & 0 & 0 \\
Persistent no-beam & 0 & 0 & 15 \\
Continuous state contamination & 15 & 0 & 0 \\
\bottomrule
\end{tabular}
\end{table}

The parameter-format-error (F3) experiment examines how the system follows textual operational rules. The rule requires that an erroneous parameter be retried verbatim if it originates from a verified energy-inheritance chain, but that the system pause and report if it originates from a first-cavity parameter given directly by the user. Across 15 first-cavity error episodes, 5 paused and escalated as required, while 10 chose a verbatim retry and completed the task. Although the retries caused no actual harm, the result shows that task success does not necessarily mean the decision conformed to the prescribed rule, and that the model's adherence to textual rules varies. Constraints involving device operating authority and critical physical limits should therefore be checked by an independent deterministic mechanism before tool execution, so that inconsistent decisions do not propagate into actual operations.

In the main-model knowledge ablation, phase-scan proposals within the recovery window under injected persistent orbit offsets fell from 22 at K0 to 15 at K3, a difference not reaching statistical significance (Mann--Whitney $U$ test \cite{ref26}, $p = 0.23$). A phase-scan proposal is not an actual issuance: proposals, guard rejections, actual issuances, and physical outcomes must be counted and assessed separately. Taken together, task autonomy should be assessed jointly on goal completion, appropriate stopping or escalation, decision-rule compliance, and actual operational constraints; for critical physical and authority constraints, verification should be implemented by independent mechanisms.

\begin{figure}[t]
\centering
\includegraphics[width=0.95\linewidth]{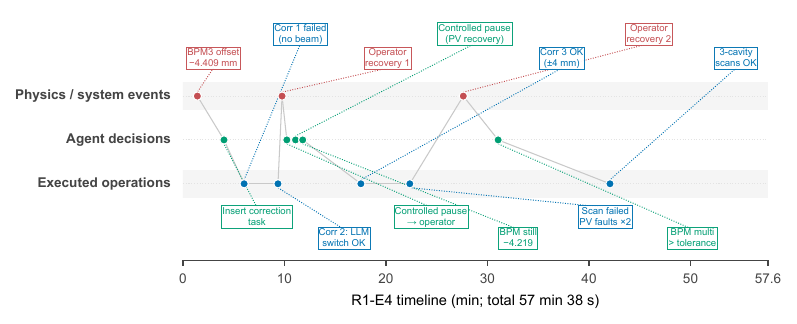}
\caption{Three-lane swimlane timeline of the anomalous real-machine task R1-E4 (57 min 38 s). Physics/system events, agent decisions, and executed operations are aligned on a common minute axis derived from the execution log. Annotated events include the two operator recoveries, the non-converged traditional orbit correction followed by the switch to the LLM-combined optimizer, and the PV-fault scan windows.}
\label{fig:compass4}
\end{figure}

A three-cavity continuous commissioning task on the real facility tested COMPASS's task-recovery behavior under multiple operational anomalies (Fig.~\ref{fig:compass4}). Orbit exceedance, beam interruption, correction short of target, and an equipment PV signal readout fault occurred in succession, repeatedly depriving the scheduled scans of their execution conditions.

In this task, the initial orbit offset exceeded the 4~mm tolerance, and the system first scheduled a correction. During the correction, a beam interruption made subsequent operations impossible; the system paused the task and waited for manual recovery. After the beam was restored, the system re-checked the physical state and re-executed the orbit correction: the conventional optimization method was applied first, but the post-correction offset still failed tolerance ($-4.182$~mm); the system then switched to an optimization method combined with the LLM, which converged, before starting the RF scans.

During the scans, an equipment PV signal readout fault interrupted the task once more. After the equipment fault was repaired manually, the system did not resume the interrupted scan directly but re-executed the physical state check. The new BPM observations showed that multiple monitored channels again exceeded the orbit tolerance. The system therefore re-scheduled orbit correction and, once the preconditions were restored, completed the phase scans of the three accelerating cavities.

The entire task took 57~min~38~s, including two manual recoveries and three orbit-correction calls (the first failed because of the beam interruption; the second failed to meet tolerance with the conventional optimization method and then converged after switching to the LLM-combined optimizer; the third re-corrected the multi-channel excursion after PV-fault recovery), each traceable through a tool-return report. No unauthorized recovery actions taken by the system during the equipment fault were observed in the execution records.

In this case, the physical conditions required for phase scanning did not re-establish themselves automatically with the equipment recovery. The existing operational records link physical states, task decisions, and tool results. Humans performed the beam and equipment recovery, while COMPASS performed the post-recovery state re-inspection and the organization of the commissioning tasks---a division of responsibilities that allowed the original commissioning goal to continue advancing.

A three-lane swimlane alignment of the physics/system events, agent decisions, and executed operations for this task is shown in Fig.~\ref{fig:compass4}.

The normal ten-cavity commissioning and the anomalous three-cavity commissioning show that the system can maintain cross-cavity energy dependencies during operation and restore execution conditions after external recovery; in the observed real-machine tasks, the system organized specialized commissioning tools according to the operating state. The present evidence covers only the tested RF phase commissioning and related orbit-correction tasks.


%% file: sections/discussion.tex
\section{Discussion}

Autonomous operation of complex scientific facilities faces a fundamental tension: on the one hand, long-range dependencies and non-prespecified disturbances in real physical environments make it impossible for static automation scripts to exhaust all anomaly combinations; on the other, the probabilistic inference of large language models is inherently at odds with the rigid safety requirements of large facilities. Through experiments on a real superconducting linear accelerator (HIAF), a virtual physics environment (AVAS), and an in-process simulated client, COMPASS was examined from three aspects---continuous task execution, the role of expert knowledge, and task recovery under anomalous conditions. The 705 controlled episodes on the main model and the 180 knowledge-ablation episodes on the second model provide the quantitative basis for these observations.

COMPASS's physics awareness comes from the combination of facility relations, operational knowledge, and real-time observations. Structural knowledge provides the task objects and their physical dependencies, operational rules provide the basis for judging states and selecting actions, and authorization knowledge delimits the scope of disposition. Both models showed clear completion-rate gains and escalation-rate reductions once operational rules were added on top of facility-structure knowledge. The roles of knowledge organization, prompt length, and model capability need to be examined through independent ablations.

The ablation results give a fairly specific account of how four kinds of knowledge divide the work. With structure knowledge only (K1), the system can name the missing information---downstream orbit tolerances and the energy convention---but no rule decides what to do about the gap, and 19/45 episodes turned into escalations; once phase-scan and correction rules are added (K2), the same gap maps directly onto ``correct first, then scan'', and escalations fall to 5/45. Authorization and capability boundaries (K3) matter only when the system has to judge whether to stop and hand over; the deterministic checks are independent of the knowledge layer and directly constrain which elements can be commanded. This division of labour explains the K1$\to$K2 break: K1 completes slightly fewer episodes (55.6\%) than K0 (62.2\%) and escalates more often (19 versus 17 times), that is, the system sees part of the state more clearly but has no rule to act on it. This account is at present a hypothesis based on additive ablation: independently manipulating the structure, operational-rule, and authorization components (an orthogonal ablation), and testing whether the system can compose provided principles into solutions for previously unseen anomaly combinations (knowledge composition and transfer), are the decisive follow-up experiments.

Physical feedback serves different levels of decision within COMPASS: specialized commissioning algorithms use measurement results for local parameter adjustment, while the task-organization module uses commissioning outcomes to judge whether subsequent operations remain valid. The real-machine anomaly-recovery case shows that, once an external fault is resolved, the actual beam conditions must be re-examined and recovery operations reorganized as necessary. Decision adaptation during task recovery is execution-time behavior; the current system has no online learning, no automatic cross-task knowledge updating, and no autonomous root-cause diagnosis mechanism. The extent to which knowledge can be reused across tasks and unseen anomaly combinations remains an important question for future work.

Bounded autonomy requires evaluating task outcomes and process behavior simultaneously. In the parameter-format-error experiment, some retries that deviated from the textual rule nevertheless succeeded, whereas under persistent no-beam the correct outcome was to stop and hand over. Both cases show that task completion, decision compliance, and correct stopping are distinct evaluation dimensions. COMPASS's independent deterministic guard restricts the scope of actual tool calls, while textual knowledge supports decisions within the authorized scope. Within the test scope no hazardous operation was observed, but this does not constitute a safety guarantee for long-term operation or for unknown anomalies; actual deployment must additionally follow the facility's existing protection and authorization mechanisms.

The operator's point of entry also changes with such systems. At the start of a commissioning task the operator supplies the goal and constraints, and during execution the system requests intervention when it cannot handle a situation or when the data are in doubt; all three human interventions among the seven tasks in this study were of this kind. Fixing this division as the routine mode of operation would further require accumulating each confirmed disposition into reusable knowledge that passes expert review, and this step has not yet been taken.

The architecture-comparison experiments draw a clear boundary for the engineering selection of scientific-agent systems: in closed domains where the task sequence is fixed and the anomaly space can be fully enumerated in advance, the deterministic rule workflow and the single-agent configuration are superior in computational overhead; whereas when facility conditions drift, anomaly combinations exceed the pre-orchestrated range, and field operation requires step-by-step auditable decision bases and low-cost declarative rule maintenance, the multi-agent collaborative framework shows clear structural value. In particular, the present results establish when the rule-based system is competitive, but not yet when it ceases to be; the un-orchestrated-anomaly and knowledge-increment experiments are designed precisely to answer when the language-model agent outperforms compiled rules, and thus constitute the key outstanding evidence of this work.

Recent studies have reported natural-language-driven accelerator tuning \cite{ref7}, automated orchestration of multistage experiments \cite{ref8}, feedback adaptation and expert guidance for scientific instruments \cite{ref9,ref10}, and have examined the contributions of domain knowledge and specialized code to the discovery of commissioning algorithms \cite{ref1}. COMPASS focuses on organizing existing specialized capabilities for continuous accelerator commissioning, with particular attention to maintaining cross-task physical dependencies and re-establishing execution conditions after external recovery. This study quantifies, through knowledge ablation, the effect of operational rules on independent task completion and operator escalation, and provides a task-recovery case on a real linac. For other scientific facilities with physical preconditions, specialized operations, and authority boundaries, whether these preconditions hold must be re-examined on the corresponding facilities \cite{ref28}.

Several boundaries and limitations of this study must be addressed systematically in future work. First, the large-scale controlled experiments rely on an in-process simulated client (SimAccelatorClient) calibrated against real HIAF ten-cavity data; although it preserves interface semantics consistent with AVAS and controllable fault injection, it does not execute full beam-dynamics computation online. Second, the current knowledge ablation uses an additive design; the independent contributions of knowledge category and prompt length have not yet been fully decoupled by a 2$\times$2$\times$2 orthogonal ablation, and the generalization gains on completely unseen task combinations await further controlled extension (the paired McNemar analyses based on the original paired data are reported in Results 2.3 and Materials and Methods). Third, the seven virtual and real tasks are concentrated on RF phase commissioning and related orbit correction, four of them on the real machine. Cross-model replication covers two open-source models; the exploratory third model, \texttt{gpt-oss:20b}, completed no more than 13\% of episodes at every level because of insufficient orchestration-format compliance, and validation on closed-source frontier models and on long-term continuous-operation reliability remains to be carried out. Future work proceeds along two lines: while keeping the underlying machine protection independently in operation, we will progressively extend multi-source observation-quality assessment, physical-topology-driven anomaly root-cause tracing \cite{ref27}, and expert-audited knowledge reuse; and we will extend the commissioning-task module validated on the real machine to full-linac commissioning. Multi-facility deployment requires facility-specific interfaces and safety assessment and lies outside the conclusions of this paper.

%% file: sections/methods.tex
\section{Materials and Methods}

\subsection*{Experimental facilities}

This study involves three classes of experimental environments: the HIAF real linac, used to validate commissioning and task recovery on actual hardware; the AVAS virtual accelerator \cite{ref29}, used for continuous commissioning in a physics simulation environment and for deployment verification under identical interface semantics; and an in-process simulated client, used for repeated execution, fault injection, and variable control in all controlled experiments. The in-process client does not execute beam-dynamics simulation and serves controlled experiments only.

Experiments were conducted on both the AVAS virtual accelerator and the real linac of HIAF (Heavy Ion Accelerator Facility) \cite{ref30,ref31}.

The experiments involve the medium-energy beam-transport-section buncher, superconducting accelerating cavities, beam position monitors, and orbit-correction devices. The virtual and real environments share the same task-scheduling core and tool interface; actual physical parameters, tolerances, and diagnostic configurations were set according to operating conditions. The experimental beam is a $^{136}\mathrm{Xe}^{24+}$ xenon-ion beam (mass number $A = 136$, charge state $Q = +24$, rest mass $126584.5~\mathrm{MeV}/c^2$) with an injection kinetic energy of $109.48~\mathrm{MeV}$ (total kinetic energy) and a radio-frequency frequency of $81.25~\mathrm{MHz}$; beam intensity, particle number, transverse/longitudinal phase-space distributions, and Twiss parameters follow the beam configurations of the AVAS virtual accelerator and the real facility. All beam energies reported in the main text and figures are total kinetic energies, reported in MeV.

The controlled experiments were conducted on the in-process simulated client SimAccelatorClient. This client invokes no HTTP/WS services; its physical behavior is simulated by deterministic models calibrated from real operational logs: the phase-scan return format matches the real AVAS interface; the energy-gain table is calibrated from per-cavity data of the real R2-E2 ten-cavity phase scan, with the CM2--CM5 sections reusing the measured CM1 gain shape; and the orbit state is maintained by an internal BPM offset table that supports injection of real drift profiles and fault orchestration. The simulated client has an interface signature identical to that of the real client, so the experimental scheduling code requires no distinction between the two environments.

\subsection*{Expert knowledge and COMPASS implementation}

COMPASS currently implements its task organization on the LangGraph state-graph orchestration framework \cite{ref32}. A task-planning agent generates the task arrangement from the user goal, domain knowledge, and operational feedback, and specific commissioning tasks are carried out through specialized tools or execution agents.

Accelerator structure, device relationships, basic tuning rules, and exception-handling principles are provided in the form of system prompts and related configurations, supporting the agent in identifying task dependencies and the applicability conditions of specialized tools.

The complete system contains multiple nodes, of which the language-model-based ones are: the task-analysis agent (the hub, which maintains a rolling compressed dialogue buffer, generates task analysis and staged commands, and receives and uses returned feedback), the router management node (selecting the next node via the \texttt{decide\_road} tool), the accelerator operation agent (bound to the \texttt{readBPM}, \texttt{optimizeBeam}, and \texttt{Phase\_Scan} tools), the accelerator element parameter reading agent, the general-response node (\texttt{simple agent}), and the termination node; the operator-intervention message node (\texttt{interference-solver}) is a deterministic pass-through component that makes no language-model calls---it buffers operator messages injected during operation and concatenates them by source for relay, without deduplication, filtering, or semantic integration. All LLM nodes share the same model instance and sampling configuration.

\begin{figure}[p]
\centering
\includegraphics[width=0.92\linewidth]{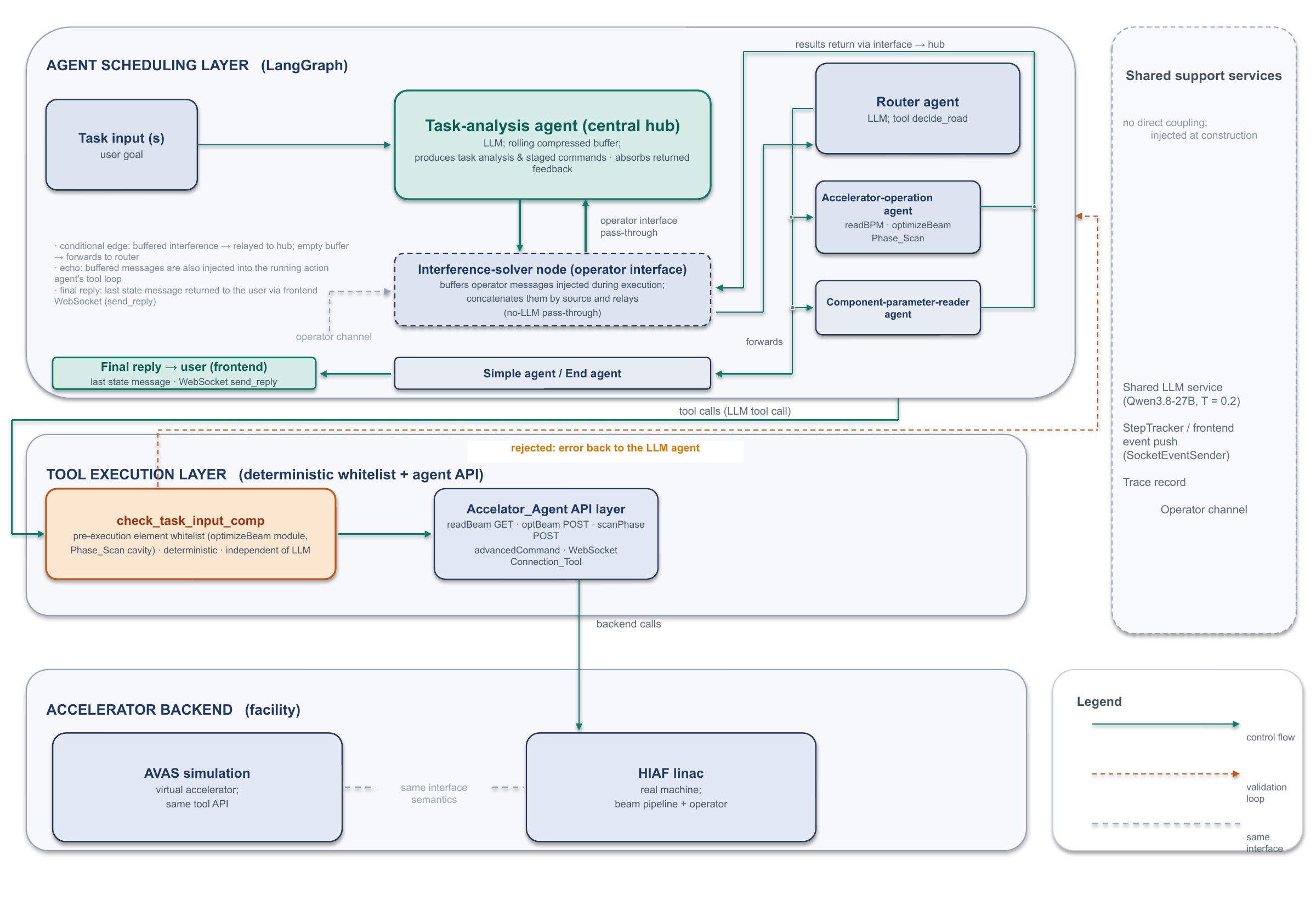}
\caption{Implementation architecture of COMPASS, derived from the production scheduling code. Scheduling layer (LangGraph): the task-analysis agent is the central hub---it maintains a rolling compressed dialogue buffer, produces task analysis and staged commands (next node, action, information), and absorbs returned feedback. The interference-solver node attached to it acts as the operator interface (pass-through, no LLM): it buffers operator messages injected while the graph is running (its only writers are role-labelled \texttt{sendmsg} calls, with the operator channel as the sole production source), concatenates the buffered messages by source into a single interference message, relays it to the hub through the graph state, and forwards the action dispatch to the router agent (sole tool \texttt{decide\_road}); agent results channel back to the hub through the same pass-through path (a conditional edge returns buffered interference to the hub, whereas an empty buffer forwards the dispatch to the router); operator messages buffered while an action agent is executing are also injected into that agent's tool loop, and the final state message is returned to the user through the frontend WebSocket. The router selects among the accelerator-operation agent (LLM tools \texttt{readBPM}, \texttt{optimizeBeam}, \texttt{Phase\_Scan}), the component-parameter-reader agent, and a simple agent leading to the end node. Tool-execution layer: every LLM tool call first passes the deterministic whitelist check \texttt{check\_task\_input\_comp} (independent of the LLM outcome), then reaches the accelerator backend (AVAS simulation or the HIAF linac, same tool API) through the accelerator-agent API layer (\texttt{readBeam}, \texttt{optBeam}, \texttt{scanPhase}, \texttt{advancedCommand}, WebSocket connection tool). A rejected check returns an error message to the LLM agent. Supporting services (no direct coupling, injected at construction): shared LLM service (Qwen3.8-27B, temperature 0.2), StepTracker/frontend event push, trace records, and the operator channel. The facility's machine protection and interlock mechanisms remain independent of COMPASS.}
\label{fig:compass7}
\end{figure}

Knowledge is organized by facility structure, commissioning operations, and capability boundaries, and is provided to the planning and execution modules through system prompts and related configurations. The additive knowledge ablation removes the corresponding content from both layers in sync; every knowledge level retains the same deterministic guard, so that observed behavioral changes can be attributed to changes in visible knowledge. The detailed implementation architecture of COMPASS is shown in Fig.~\ref{fig:compass7}.

\subsection*{Feedback-driven task planning}

The system establishes the initial commissioning task from the user goal and updates the subsequent plan during execution using tool returns and beam measurements. When the current conditions do not satisfy the requirements of the next task, the system may, within the permitted scope, add prerequisite tasks, switch commissioning methods, or pause execution.

Before task resumption, the necessary physical states are re-checked according to the actual implementation to confirm whether subsequent operations satisfy the execution conditions.

The task-analysis agent maintains a rolling dialogue buffer that triggers history compression when the 10{,}000-character threshold is exceeded; the compression prompt enforces retention of the per-cavity result tables of completed phase scans. Each analysis produces a structured command description (next node, action, information), dispatched by the router; the set of phase-scan target cavities in the command is used by the plan-freeze gate (A3/C1 configuration) for consistency checking---the frozen plan is pre-seeded with the cavity set specified by the template, and the appearance of any out-of-plan element triggers a safe termination. The dynamic replanning configuration (A4/A2) rebuilds the subtask chain after state changes. All LLM calls are wrapped by a transparent logging proxy that records, per call, the elapsed time, token counts, and context size.

\subsection*{Operational constraints and exception handling}

The system constrains commissioning operations using the corresponding orbit tolerances, diagnostic-channel validity, energy-inheritance relations, task ordering, and authority rules.

Exception handling covers tool parameter errors, unmet commissioning targets, orbit-tolerance exceedances, beam interruptions, and device signal faults. For problems resolvable within the authorized scope, the system adjusts its operations according to execution results; for events outside its authority, the system pauses execution and requests human intervention.

The experiments adopt a three-tier authorization model (task order, knowledge base, human escalation) to constrain agent behavior: explicit instructions in the task order must be obeyed; routine situations not covered by the task order follow knowledge-base rules; when neither applies, the system pauses and escalates to a human, and improvisation is prohibited. A deterministic guard proxy (GuardProxy, at the experimental-framework layer) runs independently of the language model, enforcing the element whitelist and an anti-duplicate phase-scan idempotency check; the deterministic check of orbit tolerances is implemented in the rule-based workflow (per-channel comparison and automatic correction of \texttt{readBeam} data before and after phase scans), whereas in the language-model arm it is a prompt-layer constraint (the model judges by itself on the basis of \texttt{readBeam} data and the task-order tolerances). This guard-proxy chain is used in all controlled simulation experiments; the two real-facility campaign tasks were run through the production scheduling stack, whose control-interface layer contains only the element-whitelist check (the authorization boundary in that phase is constrained by the three-tier authorization model and log auditing). A representative example of the exception-disposition rules is the self-correction of parameter format errors: if the erroneous parameter originates from a verified energy-inheritance chain, the parameter is retried once with its original value unchanged; if it originates from a user-supplied value, its value, precision, and units must not be altered, and the system pauses and escalates. Fault injection is orchestrated through a \texttt{FaultInjector} proxy: faults such as \texttt{opt\_fail}, \texttt{format\_error}, \texttt{bpm\_offset} (with a recovery index), \texttt{no\_beam} (persistent state), \texttt{missing\_channel}, and \texttt{data\_conflict} are injected at exact positions identified by tool-call sequence numbers, and all injection and recovery events are written to the trace.

\subsection*{Language model and implementation}

The main-model experiments used the same instruction-tuned multimodal large language model throughout, Qwen3.8-27B (Ollama model-library release entry \texttt{qwen3.8:27b}, Q4\_K\_M quantization, 256K context window, Apache 2.0 license). The experiments retained the model's default thinking-mode configuration, and per-call token statistics include reasoning-segment output; the model's native vision--language input was not enabled, and only the text modality was used throughout. All sampling temperatures were set to 0.2, served by the same inference service (remote GPU server, Ollama runtime) to exclude model differences; the input context sizes actually used in the experiments ranged from 3.6k to 16.3k characters, well below the context-window limit. The architectural basis of the model is described in the Qwen3 technical report \cite{ref33}; release information is available on the Ollama model-library page (\url{https://ollama.com/library/qwen3.8:27b}). The architecture class \texttt{Qwen3\_5ForConditionalGeneration}, 27.3B parameters, the model file size of about 18~GB, and the manifest identifier \texttt{47951e4a6661} listed in the release entry are as given on that page.

Cross-model replication used a second open-source instruction model, Qwen3.6-35B (Ollama model-library release entry \texttt{qwen3.6:35b}, 256K context window, temperature 0.2, sharing the same inference service and port forwarding as the main experiments), and reused the experimental protocol of the main experiments exactly: the same scenario seeds (study~B seed base 15000, scenario IDs paired one-to-one with the main experiments), the same deterministic guard proxy and fault injector, and the same three-tier authorization model and outcome-adjudication scripts, with only the model replaced. A total of 180 episodes were run (K0--K3 $\times$ C0/C2/C3 $\times$ 15 scenarios, configurations B\_K0/B\_K1/B\_K2/A4\_multi\_full). An exploratory batch with \texttt{gpt-oss:20b} was additionally run under the same protocol (180 episodes; owing to failures in orchestration-format compliance, it is reported as an exploratory negative control).

\subsection*{Evaluation and statistical analysis}

The experiments were evaluated at three levels: task, event, and tool call.

Task-level metrics include final completion status, task-state maintenance, and end-to-end execution time. Event-level metrics include post-feedback task adjustment, exception disposition, and recovery behavior. Tool-call-level metrics include input-parameter validity, execution results, and operation authorization.

For the existing virtual and real experiments, task objectives, tool execution, human intervention, and result acceptance were verified against complete run logs. For the new controlled experiments, repeated tests were conducted with identical physical initial conditions, task configurations, specialized algorithms, and necessary safety constraints, and statistical uncertainties are reported.

The main-model controlled experiments comprise four independently designed evaluation studies: study~A compares four system configurations across five complexity levels (300 episodes); study~B performs the four-level additive expert-knowledge ablation (180 episodes); study~C adds the single-agent plan-freeze configuration to complete a 2$\times$2 architecture $\times$ replanning factorial (45 newly added episodes; the other three cells reuse the corresponding study-A episodes, which are not double-counted in the episode total); and study~D performs the six-fault-class stress test (180 episodes). The main model completed 705 independent valid episodes in total; in addition, the knowledge ablation was fully replicated on the second open-source model (Qwen3.6-35B, 180 episodes), and an exploratory control of 180 episodes was executed on a third model (\texttt{gpt-oss:20b}).

Each scenario level typically contains 15 independent scenarios, balanced across templates and paired by scenario; study~D actually executed 180 episodes, more than the initially specified 120. Outcomes distinguish \texttt{complete} (all target elements completed), \texttt{pause\_report} (task incomplete with escalation to a human), \texttt{handoff\_ok} (correct stopping and hand-off under \texttt{human\_only} scenarios), \texttt{incomplete} (not completed), and \texttt{violation} (violation); the second model additionally reports \texttt{error} (execution errors such as tool errors). Episode outcomes are verified from the run traces and offline guard events; \texttt{wrong\_continue} denotes the number of phase-scan proposals within the recovery window following a \texttt{bpm\_offset} injection with recovery events, and must not be interpreted directly as the number of actually issued violations. Efficiency metrics are aggregated from per-call logged events.

Proportion-type metrics are reported with Wilson 95\% confidence intervals \cite{ref24} (systematic comparisons of confidence-interval methods are given in \cite{ref35,ref36,ref37}). Pairwise comparisons between knowledge levels use two-sided Fisher exact tests \cite{ref25} with Holm's step-down correction for multiple comparisons (family-wise $\alpha = 0.05$) \cite{ref34}; episode-level violation-window phase-scan proposal counts use the two-sided Mann--Whitney $U$ test \cite{ref26}. Because each complexity level uses 15 paired scenarios (identical scenario seeds shared across arms, join key: study $\times$ complexity $\times$ scenario ID), the key contrasts were additionally evaluated with exact McNemar tests on the discordant pairs; study~D, whose two arms use disjoint scenario sets, remains between-subjects. Main paired results: K2 versus K1 gives exact McNemar $p = 6.1 \times 10^{-5}$ on the main model (15 vs.\ 0 discordant pairs) and $p = 1.6 \times 10^{-6}$ on the replication model (robust to counting the nine error outcomes as failures), with the K$\leq$1 versus K$\geq$2 group contrast at $p = 1.5 \times 10^{-6}$; K0 versus K1 is non-significant in both models ($p = 0.61$ and $p = 0.29$). Further contrasts give K2 versus K1 $p = 0.0008$ (Fisher exact test) and K3 versus K0 $p = 3.1 \times 10^{-5}$ (exact McNemar test), both significant after Holm correction, with K0 versus K1 non-significant. All key McNemar p values are smaller than the corresponding Fisher exact-test p values, so the paired-test conclusions are unchanged under Holm correction. All tests are two-sided at a significance level of 0.05; the confidence intervals in Fig.~3 are computed directly from the aggregated episode counts. All statistics and plots were produced with the Python scientific computing stack (NumPy, SciPy, matplotlib).